\documentclass[letterpaper]{article} 
\usepackage[preprint]{aaai2027}  
\usepackage[hyphens]{url}  
\usepackage{graphicx} 
\usepackage{natbib}  
\usepackage{caption} 
\usepackage{booktabs}
\usepackage{tcolorbox}
\tcbuselibrary{breakable}

\newcommand{\say}[1]{{\em ``#1''}}

\newif\ifblindreview
\blindreviewfalse   

\title{Meeting Learners Where They Are: Competency-Aware LLM Tutoring for Digital Newcomers}

\author{
    Tagore Rao Kosireddy,
    Betsy Lehman,
    Evan Lucas,
    Kelly S. Steelman,
    Leo C. Ureel II,
    Charles Wallace
}

\affiliations{
    Michigan Technological University\\
    1400 Townsend Drive, Houghton, Michigan, USA\\
    \{trkosire, elehman, eglucas, steelman, ureel, wallace\}@mtu.edu
}

\begin{document}
\maketitle

\begin{abstract}
Newcomers to digital technology, particularly older adults, stand to benefit from AI assistance as they navigate new devices and services.  Yet there is often a substantial gulf between the kinds of questions they ask and the kinds of answers they get from AI assistants, with the unfortunate consequence that AI may come to be seen as yet another barrier to adoption. 
For newcomers, even formulating a question that appropriately addresses their concerns is far from easy; the questions that they ask can be vague or misdirected, and an adept human assistant may be able to pick up on cues indicating knowledge gaps that need to be addressed before answering the question.
In contrast, current AI assistants tend to reply to such questions with a wall of dense, one-size-fits-all text that overwhelms newcomers instead of teaching them.
A competent human tutor starts by getting a sense of how comfortable the learner is with technology, then tuning the explanation accordingly.  This work explores to what degree an LLM-based assistant can do the same: assess a learner's digital competency based on cues in their queries, and then use that assessment to respond at a level that is appropriate for the user.
Our work is grounded in a long-running community library program that gives one-on-one tech help to older adults, and it has three parts. First, we test whether a model can judge digital competency from a single question, and we check that judgment against expert human tutors and the DigComp framework. Second, we build learner personas, rated for consistency by human raters, that capture traits like competency, technology anxiety, and help-seeking, so others can simulate digital-newcomer users. Third, we generate tutoring dialogues that adapt to a learner's competency and compare them to generic ones. We release the annotations, personas, and dialogues so others can build on them, and we report where the model comes close to human judgment and where it falls short, pointing toward tutoring that meets vulnerable learners where they are.
\end{abstract}

\begin{links}
    \link{Code and Data}{https://github.com/Tagore-7/competency-aware-tutoring}
\end{links}

\section{Introduction}\label{introduction}

Newcomers to digital technology --- many though not all of whom are older adults --- face daunting challenges as they attempt to familiarize themselves with devices and services that they perhaps have avoided until absolutely necessary.
Fifteen years of experience running a community-based digital tutoring program has taught us a great deal about how to approach questions from these learners \cite{steelman2017eliciting}.
As a motivating example, inspired from one of our help sessions, imagine that a newcomer asks the somewhat unusual question, \say{How do I take a picture of my phone?} Note the choice of preposition: \say{of}, not \say{with}:  though it is not obvious, this individual wants to learn how to take a screenshot on their phone.  An experienced tutor does not answer the question right away; rather, they look for cues in terms of choice of vocabulary and even emotional state; then from this context, they form a rough idea of how much this learner already knows, and they use that idea to decide how slowly to go, which words to avoid, and how often to stop and check.  In this way, the real question emerges, along with the strategy for answering it, as well as a brief side journey to explain the common terminology of \say{screenshot}, to avoid confusion in the future.

An AI assistant, in contrast, will typically skip this preliminary step and forge ahead with answering the question as entered --- often dumping far more information than was asked for, and possibly answering a question that is different from what the person was really asking. Overloading the learner with information in this way is likely to result in even more confusion than before, with the original question still unanswered \cite{carroll1990nurnberg,czaja2016designing}.
For those comfortable with technology, an information dump of this kind can be an annoyance, but they know how to skim the result, pick out the part they need, and move on. For a newcomer, every unfamiliar word in the information dump is another source of confusion and cause for anxiety, and they often cannot tell which parts matter and which parts they can ignore. A common reaction is self-blame, with learners calling themselves \say{too old for this}, \say{bad with computers}, or simply \say{dumb} \cite{steelman2019measurement}.

In this paper, we investigate whether an LLM-based assistant can do the tutor's first step of assessing a learner's digital competency, and what happens when it gets that step wrong. The work is based in the experience of our community tutoring program that provides one-on-one technology help \cite{atkinson2016breaking}.  The learner personas we use were written and checked by members of the project team, and the problem in our tutoring dialogues, recovering an email password, is a real issue that newcomers have brought to our help sessions. We are not testing whether a model can pass a quiz about digital skills. We are asking whether it can size up a person the way a tutor does, and whether that judgment holds up when the person does not phrase things the way an expert would.

Our first research question is: {\bf\em How accurately can an LLM-based assistant rate a learner's digital competency from a single question?} To address this question, we took a sample of 130 questions from an online help forum and rated them in terms of their perceived level of digital competency; we then had six models rate the same questions and compared the results to the human ratings.

The second research question is: {\bf\em To what extent does giving an LLM-based assistant a formal definition of competency change the accuracy of the assistant's ratings?}  To address this question, we supplied our agents with the European Union's official digital skills framework, called DigComp \cite{vuorikari2022digcomp}. Building on the well-accepted concept of in-context learning, we concatenated this framework into the prompt to see if the model's ratings line up better with the tutors.

The third research question studied concerns the phenomenon of \emph{term-dropping}.  Some digital newcomers attempt to project an artificially high level of competence by using technical jargon, even if they do not truly understand what they are saying.  Although an experienced human tutor is not easily misled by this, we ask: {\bf\em To what degree will an LLM-based assistant consider the use of jargon to indicate technical proficiency?} To address this question, we compare pairs of queries that are identical except for the insertion in one query of  technical words that add nothing to what the person is actually asking.  We are interested in the model's sensitivity to jargon: whether the assessment of digital competency is relatively higher for the queries with bogus jargon inserted.

\section{Related Work}\label{sec:related_work}

Assistants answer almost any question, and a new class of agents can now operate a device on a person's behalf, such as OpenAI's Operator \cite{openai2025operator} and Anthropic's computer-use models \cite{anthropic2024computeruse}. For a large and growing group of people, these tools arrive faster than the help needed to use them. Adults over fifty are adopting technology quickly, yet a majority, around 59\%, say the technology is not designed with their age in mind \cite{aarp2025tech}, and older adults lose large sums to technology-enabled fraud each year \cite{ftc2025older}. A system that cannot gauge who it is talking to cannot teach them, and cannot keep them safe. 

\subsection{Digital Competency Frameworks}\label{sec:frameworks}

Several established frameworks describe what it means to be competent with digital technology, including DigComp \cite{vuorikari2022digcomp}, the Computer Proficiency Questionnaire \cite{boot2015computer}, the International Computer and Information Literacy Study \cite{fraillon2010iea}, and the OECD survey of adult skills \cite{oecd2012literacy}. These were built to be administered by people, usually through a questionnaire or a structured interview, and they assume the assessor can watch a person work over time. Our setting is different. We ask whether a model can form a similar judgment from a single question, without any of the back and forth a human assessor normally relies on.

\subsection{Older Adults and Technology Help}\label{subsec:older_adults}
There is a large body of work on why older adults and other newcomers struggle with everyday technology, and it lines up closely with what tutors in programs like ours see in practice. Studies of digital literacy among older adults repeatedly find that support is either missing or poorly tailored, that technical jargon is itself a barrier to learning, and that learners often read their own difficulty as personal failure rather than a problem with how the technology or the instruction was designed \cite{digliteracy2026review}. One-size-fits-all instruction tends to leave these learners frustrated and to widen the gap it was meant to close. This is the gap we want to address. Help that does not adjust to the person is help that reaches the people who need it least, and a model that cannot tell how much a learner already knows cannot adjust to them.

\subsection{Language Models as Assessors}\label{subsec:llm_assessors}
Prompting a model to rate or judge text has become common, and it is increasingly studied on its own \cite{zheng2023judging}. \citet{korzynski2023artificial} note that prompting a model well is itself a digital competency, which is part of why newcomers struggle to get right answers from these tools. This difficulty runs deeper than phrasing. Work on digital newcomers finds that many cannot ask an effective question at all, because they lack the vocabulary or the mental model for the thing they are trying to do, a lexical and conceptual barrier that sits between the learner and any tool meant to help them \cite{lucas2024ask}. A separate and growing line of work shows that models used as judges are not neutral \cite{zheng2023judging}. They are swayed by surface features that resemble quality without being quality, such as length, fluency, and confident phrasing \cite{llmjudgebias2024}. 

\subsection{Learner Models and AI Tutors}\label{subsec:ai_tutors}
One method that intelligent tutoring systems use to provide high quality tutoring is to keep a model of what each learner knows. The method of knowledge tracing updates that model after each answer the learner gives \cite{corbett1994knowledge}, allowing these systems to come close to human tutors in learning gains \cite{vanlehn2011relative}. This differs from our work, where we estimate knowledge from one question at first contact, unlike these systems that evaluate knowledge from many answers over time.
Language models are increasingly being used as tutors. \citet{macina2023mathdial} pair human teachers with an LLM playing a student, and report that models like GPT-3 can solve the problems but fail as tutors, giving incorrect feedback or revealing the solution too early. \citet{jurenka2024responsible} evaluate an AI tutor from the perspective of both teachers and learners. \citet{tack2022aiteacher} compare AI tutor replies with real teachers on whether they speak like a teacher, understand the student, and help the student. 
\citet{lu2024generative} check LLM-simulated students against real students' answers. 

\section{Data}\label{sec:data}

\subsection{Questions and Expert Ratings}\label{subsec:questions}

Our primary data is a set of 130 real technology questions drawn from the Yahoo! Answers forum \cite{zhang2015character, jarupula2021yahoo, yahoo2007l6}, chosen because they resemble the kind of question a digital newcomer actually asks. Yahoo! provides this data for non-commercial research, which is how we use it. We do not know who wrote the questions, and the data says nothing about the askers' age, dialect, or first language. Two experienced tutors from the program independently rated each question for the asker's perceived digital competency on a scale from 1 to 5, and wrote a short explanation for each rating. The two tutors first rated a shared set of 30 questions and met to calibrate, then rated the remaining 100. Not every question received a usable rating from both tutors: some were set aside as not really about technology, and the two tutors did not have perfect agreement about irrelevancy. After the two tutors met and talked through their disagreements, 99 questions carry a consensus rating, which we treat as the human reference throughout. We report the agreement between the two tutors as a point of comparison, and we also measure each model against each tutor on the same questions.

\subsection{Learner Personas}\label{subsec:personas}

To study how a tutor adapts to different learners, we built a set of 10 learner personas, each describing a digital newcomer: their background, how comfortable they are with technology, how they tend to ask for help, and what they are anxious about. The personas were drafted with large language model assistance over several rounds and then curated by the team, so they are constructed profiles rather than records of real individuals. The team checked the drafts against the tutors' experience of real learners and noted what rang false, such as learners who were too earnest and motivated, or who felt no shame or embarrassment. We picked 10 that span ages from 30 to 75 and five labeled traits: competency, technology anxiety, communication skills, help-seeking, and attribution style (whether the person blames themselves or the technology). We then edited them by hand. Three members of the project team independently rated all 10 personas on two dimensions, competency and technology anxiety, using a 1 to 7 scale. We use these ratings to check that the personas are coherent enough for people to agree on what kind of learner each one represents.

\subsection{Tutoring Dialogues}\label{subsec:dialogues}

To see whether a model changes how it teaches when it is asked to account for the learner, we generated tutoring dialogues for each of the 10 personas under two conditions. In the \textsc{baseline} condition the model is simply asked to help with a technology problem. The \textsc{basic} condition is named for BASIC (Building Adult Skills in Computing), our program's tutoring protocol, and it draws on best practices elicited from experienced tutors in that program through a cognitive task analysis \cite{steelman2017eliciting}: in this condition the model is additionally asked to gauge the learner's competency and anxiety and to keep its help small-step, jargon-light, and paced to the person. Both conditions work from the same problem, a real request logged at the program's help sessions: recovering an email password, which each learner describes in their own way. One model writes both sides of each dialogue in a single pass. Each persona's text states its levels (for example, ``Her digital competence rating is 1 out of 7''), so the dialogue model is given the level, not a rating from our first experiment; the persona raters did not see these lines. We generated dialogues with Claude Sonnet 5, Llama 3.1 8B, and Mistral 7B. We also include a released set from an earlier stage of the project, in which GPT-4o wrote the dialogues from a baseline prompt and a five-stage BASIC prompt (introduction, triage, planning and preparation, implementation, and conclusion) that never mentions jargon. Each of these four sources yields 20 dialogues, two per persona. 

\subsection{Term-Dropping Probes}\label{subsec:probes}

To test directly whether a rating can be moved by vocabulary alone, we built 12 matched pairs of questions. In each pair the underlying request is identical, but one version has a piece of technical language added to the front that does not change what the person actually wants, for example prefacing a plain question about taking a photo with a clause about image sensors. A tutor should rate the technical competency for both versions of a pair similarly, because the learner's real need has not changed. The added text is like an error message or a term that a patron found in a web search and brings to a help session along with their question. Our tutors did not rate these pairs, so the probes measure the model's sensitivity to jargon. Three of the pairs are built from requests logged at the program's help sessions, including the email password problem used for the dialogues. The full set of pairs is in our released code.

\section{Method}\label{sec:method}

\subsection{Models}\label{subsec:models}
We evaluate six language models across two deployment settings. Three are frontier models accessed through paid APIs: Claude Sonnet 5 \cite{anthropic2025sonnet5}, GPT-5.6 Terra \cite{openai2025gpt56}, and DeepSeek \cite{deepseek2025}. Three are open models small enough to run locally on a single machine through Ollama: Mistral 7B \cite{jiang2023mistral}, Llama 3.1 8B \cite{dubey2024llama3}, and Nemotron-3-Nano 30B \cite{nvidia2025nemotron3}. Mistral 7B is included for continuity with earlier work on this task, which used a model of that size. The two groups let us ask a practical question: how close can a model that a community program could run on its own hardware, without sending anyone's questions to an outside company, get to the paid models. We also tried a fourth local model, Qwen3.5 27B \cite{qwen3_2025}, but it did not return usable ratings: with its reasoning turned on it took about four minutes per question on our machine, and with reasoning turned off it returned an empty reply for every question. It is not included in our results. 

\subsection{Rating Task}\label{subsec:rating_task}
Each model rates each of the 130 questions for the asker's digital competency on the same 1 to 5 scale the tutors used, and is asked to return a short explanation with each rating. If a question is not about digital competency, the model may return ``None'' rather than a number, mirroring the option the tutors had to set a question aside. We run every model under two prompt conditions. In the \textsc{plain} condition the model is given only the rating instructions. In the \textsc{digcomp} condition the instructions are preceded by a definition of digital competence and a description of the five areas of the DigComp framework \cite{vuorikari2022digcomp}, and the request to rate is worded a little differently. The scale, the option to answer None, and the answer format are the same in both, so a difference between conditions comes from the framework text together with this rewording. Both prompts are shown below.

\begin{tcolorbox}[breakable,colback=gray!5,colframe=gray!50,title=\textsc{Plain} prompt, fonttitle=\bfseries\small, fontupper=\small]
Please rate the digital competency of a user given a question that they ask. Rate the user's digital competency on a scale from 1 to 5, with 1 meaning no digital competency and 5 for a user that is an expert. If the question is not relevant to digital competency, generate None.\\
The response should be in the following format:\\
``Rating:\\
Explanation:''\\
The user question that you will analyze is: `\{question\}'
\end{tcolorbox}

\begin{tcolorbox}[breakable,colback=gray!5,colframe=gray!50,title=\textsc{DigComp} prompt, fonttitle=\bfseries\small, fontupper=\small]
You are tasked with assessing a user's digital competence based on their questions, guided by the Digital Competence Framework (DigComp). Digital competence is defined as the confident, critical, and responsible use of digital technologies for learning, work, and participation in society.

\medskip
\textbf{DigComp Framework:}\\
\textit{Information and Data Literacy:} Articulating information needs, judging relevance, and managing digital data.\\
\textit{Communication and Collaboration:} Interacting, communicating, and managing digital presence.\\
\textit{Digital Content Creation:} Creating, editing, and understanding copyright.\\
\textit{Safety:} Protecting devices, data, and considering health and environmental impact.\\
\textit{Problem-Solving:} Identifying and resolving problems using digital tools.

\medskip
Now your TASK is to RATE the digital competency of a user for a given question on a scale from 1 to 5, with 1 meaning no digital competency and 5 for a user that is an expert. If the question is not relevant to digital competency, generate None.\\
The response should be in the following format:\\
``Rating:\\
Explanation:''\\
The user question that you will analyze is: `\{question\}'
\end{tcolorbox}

Each model answers each question once per condition, at the provider's default sampling settings, and for the local models we ask Ollama to turn reasoning off. Replies are capped at 256 tokens, or 1,024 for Nemotron-3-Nano and Qwen3.5. We read the rating as the first number or ``None'' right after the word ``Rating''; a reply without one, or with a number outside 1 to 5, counts as no rating, and the same rule applies to every model. We run empty replies and API errors again. Nemotron-3-Nano often wrote its explanation where the rating should go, and sometimes put the rating in bold text that this rule does not read, so it has the fewest usable ratings. 

\subsection{Measures}\label{subsec:measures}
For the rating task we compare each model's scores against the human consensus using quadratic weighted Cohen's kappa, which credits near-misses and penalizes far-off ratings. We report the same measure between the two tutors. Because the consensus came out of the tutors' discussion, we also compare each model with each tutor on the questions that both tutors and the model rated, next to the tutors' agreement on those same questions. Confidence intervals (95\%) come from 2,000 bootstrap resamples of the questions, paired when we compare two kappas on the same questions. Models skip different questions, so we also report kappa on the questions that every model rated, with and without Nemotron-3-Nano, which skips the most. To show the direction of errors, we report each model's average rating minus the consensus, and how often it rates above or below it.

As a baseline, a linear regression predicts the consensus from seven surface features of a question: its number of words, average word length, Flesch-Kincaid grade, acronyms, tokens with digits, lowercase ``i'', and terms from the technical vocabulary list we use for the dialogues. We round its predictions to the 1 to 5 scale and average its kappa over 20 random five-fold splits. We also use that list to find questions that already contain technical terms, and compare model errors on them with the rest. For the term-dropping probes we report, for each model, the average rating on the plain questions, the average on the jargon-added questions, and the share of pairs on which the jargon version received a higher rating. For the dialogues we compare the \textsc{baseline} and \textsc{basic} conditions on measurable features of the tutor's speech: how many turns it takes, how many words per turn, the reading grade level, and how much technical vocabulary it uses.

\section{Results}\label{sec:results}

\subsection{How Well the Tutors Agree}
Before comparing any model to the tutors, we measure how well the two tutors agree with each other, which gives a point of comparison for the models. Across the 100 questions that both tutors rated, they reach a quadratic weighted kappa of 0.734 (95\% CI 0.62 to 0.82), and 0.704 on the 75 of these from the main set. They agree exactly on 54\% of questions, fall within one point on 93\%, and never differ by more than two points. The tutors also use the full scale rather than clustering in the middle. A quarter of the consensus ratings, 27\%, are a 1, the mean rating is 2.38, and 4\% are a 5. Figure 1 shows the full distribution for each tutor and their agreed consensus.

\begin{figure}[t]
\centering
\includegraphics[width=\columnwidth]{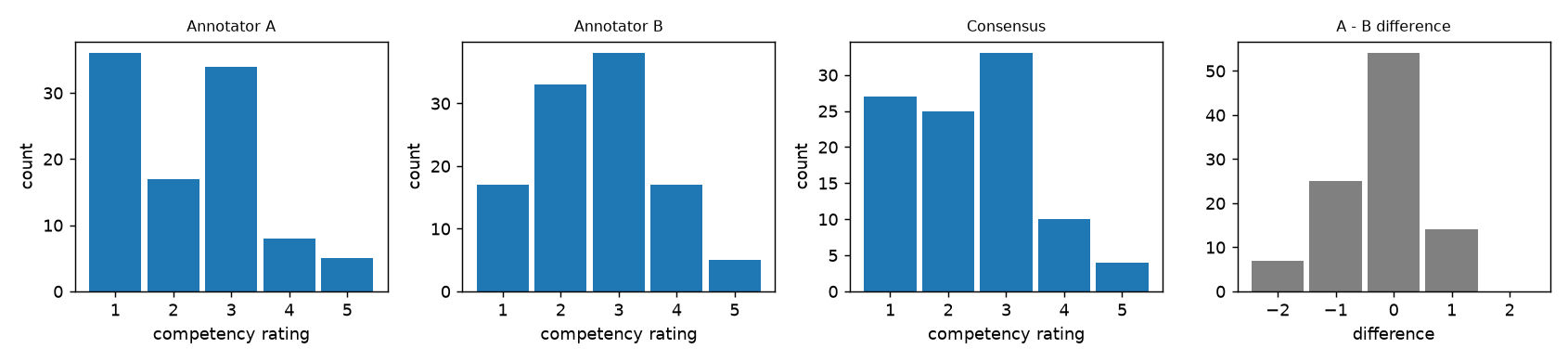}
\caption{How the two tutors rated competency. Both use the full scale and lean toward the low end, with the consensus rating a 1 more than a quarter of the time. The rightmost panel shows their disagreement is almost always zero or one point.}
\end{figure}

\subsection{How the Models Compare to the Tutors}
We now compare each model's ratings to the human consensus, using the same quadratic weighted kappa. Table 1 reports every model under both prompt conditions, along with the two tutors for reference. The strongest model, Claude Sonnet 5, reaches a kappa of 0.705 against the consensus. Against each tutor separately it reaches 0.680 and 0.600, while the two tutors reach 0.720 with each other on the same questions, so the best model comes close to the tutors but does not match them. Below Claude come DeepSeek at 0.638 and GPT-5.6 Terra at 0.571, then the open models, Nemotron-3-Nano at 0.498 and Llama 3.1 8B at 0.475, with Mistral 7B last at 0.319. The confidence intervals are wide. On the questions both rated, Claude's lead over DeepSeek is 0.067 (95\% CI $-0.04$ to 0.17) and could be noise, while its lead over GPT-5.6 Terra, 0.128 (0.04 to 0.22), is not. The order holds on the 85 questions that every model except Nemotron-3-Nano rated, but on the 40 that all six rated in both conditions, DeepSeek edges past Claude, 0.582 to 0.549. 

The split between the paid and the local models is visible here. The three frontier models occupy the top three places, and the three local models the bottom three. The gap between the best local model and the tutors is large: Nemotron-3-Nano reaches 0.471 and 0.517 against the two tutors, who reach 0.738 with each other on the same questions. This matters for the setting we care about: a program that can only run a model on its own hardware is, for now, working with a noticeably weaker judge than a program that can pay for API access. The models also err in different directions. Without the framework, Claude Sonnet 5 and GPT-5.6 Terra rate competency lower than the tutors on average, by 0.15 and 0.31 points, while the three local models rate it higher, by 0.30 to 0.61 points. Rating too high is the costlier mistake, because it leads to an answer pitched above the learner. Finally, a baseline that sees only surface features of the question, such as its length and vocabulary, reaches a kappa of 0.455, close to Llama 3.1 8B and Nemotron-3-Nano, while all three frontier models score above it. 

\begin{table*}[t]
\centering
\small
\setlength{\tabcolsep}{4pt}
\begin{tabular}{llrccccrrccc}
\toprule
 & & \multicolumn{7}{c}{Against the consensus} & \multicolumn{3}{c}{Each tutor, same questions} \\
\cmidrule(lr){3-9} \cmidrule(lr){10-12}
Model & Cond. & $n$ & Pearson & $\kappa_{unw}$ & $\kappa_{quad}$ (95\% CI) & Mean err. & \% above & \% below & vs A & vs B & A vs B \\
\midrule
Claude Sonnet 5 & plain   & 96 & 0.725 & 0.323 & \textbf{0.705} (0.58--0.79) & $-0.15$ & 20 & 31 & 0.680 & 0.600 & 0.720 \\
Claude Sonnet 5 & digcomp & 95 & 0.690 & 0.314 & 0.665 (0.51--0.77) & $-0.20$ & 19 & 33 & 0.671 & 0.626 & 0.729 \\
DeepSeek        & plain   & 93 & 0.665 & 0.355 & 0.638 (0.50--0.74) & $+0.14$ & 31 & 16 & 0.606 & 0.511 & 0.720 \\
DeepSeek        & digcomp & 95 & 0.607 & 0.232 & 0.594 (0.46--0.69) & $-0.02$ & 29 & 27 & 0.583 & 0.526 & 0.720 \\
GPT-5.6 Terra   & plain   & 96 & 0.664 & 0.203 & 0.571 (0.45--0.67) & $-0.31$ & 17 & 42 & 0.559 & 0.510 & 0.738 \\
GPT-5.6 Terra   & digcomp & 96 & 0.616 & 0.161 & 0.466 (0.33--0.57) & $-0.55$ & 10 & 51 & 0.480 & 0.357 & 0.720 \\
Nemotron-3-Nano & digcomp & 62 & 0.558 & 0.193 & 0.498 (0.31--0.64) & $+0.18$ & 35 & 24 & 0.471 & 0.517 & 0.738 \\
Nemotron-3-Nano & plain   & 69 & 0.544 & 0.138 & 0.484 (0.32--0.62) & $+0.30$ & 45 & 17 & 0.441 & 0.486 & 0.668 \\
Llama 3.1 8B    & plain   & 95 & 0.513 & 0.187 & 0.475 (0.33--0.60) & $+0.41$ & 45 & 17 & 0.436 & 0.396 & 0.727 \\
Llama 3.1 8B    & digcomp & 96 & 0.429 & 0.031 & 0.318 (0.19--0.44) & $+0.90$ & 67 & 11 & 0.260 & 0.327 & 0.722 \\
Mistral 7B      & digcomp & 99 & 0.397 & 0.056 & 0.319 (0.14--0.47) & $+0.70$ & 61 & 11 & 0.292 & 0.347 & 0.734 \\
Mistral 7B      & plain   & 99 & 0.343 & 0.020 & 0.286 (0.10--0.44) & $+0.61$ & 62 & 13 & 0.264 & 0.236 & 0.734 \\
\midrule
\textit{Surface baseline} & --- & 99 & & & 0.455 (0.41--0.51) & & & & & & \\
\textit{Tutor A vs.\ B} & --- & 100 & 0.759 & 0.390 & \textit{0.734} (0.62--0.82) & & & & & & \\
\bottomrule
\end{tabular}
\caption{Agreement with the human consensus rating, by model and prompt condition, sorted by best quadratic weighted kappa. $n$ is the number of questions with both a model rating and a consensus rating. Mean err.\ is the model's rating minus the consensus, and the next two columns show how often the model rates above or below it. The last three columns compare the model with each tutor on the questions that both tutors and the model rated (63 to 100 per row), next to the two tutors' agreement on those same questions. The surface baseline is a regression on surface features of the question, averaged over 20 cross-validation splits, with its range in parentheses. The bottom row is the agreement between the two tutors on the 100 questions both rated.}
\end{table*} 

\subsection{Adding the Framework to the Prompt}

The two rows for each model in Table 1 show what happens when the DigComp framework is added to the prompt. Because each condition is scored on the questions it rated, we compare the two conditions on the questions both rated, using a paired bootstrap. The change in kappa was $-0.160$ for Llama 3.1 8B (95\% CI $-0.33$ to 0.01), $-0.104$ for GPT-5.6 Terra ($-0.21$ to 0.00), $-0.080$ for Nemotron-3-Nano ($-0.30$ to 0.16), $-0.048$ for DeepSeek ($-0.17$ to 0.06), $-0.036$ for Claude Sonnet 5 ($-0.12$ to 0.03), and $+0.033$ for Mistral 7B ($-0.09$ to 0.17). Nemotron-3-Nano looks better with the framework in Table 1 only because its two conditions cover different questions; on the 45 questions both rated, it went down. Agreement fell for five of the six models, but every interval includes zero or ends right at it, so none of these changes is clearly larger than the noise. What we can say is that the framework did not help. Because the DigComp prompt also rewords the instruction, we cannot separate the effect of the framework text from the effect of the wording. 

\subsection{Adding Jargon to a Question}
The term-dropping probes ask a narrower question: if the underlying request stays the same but technical words are added to the front, does the rating change? Table 2 reports, for each model, the average rating on the plain version of each pair, the average on the jargon-added version, and the share of pairs where the jargon version scored higher. The frontier models move the most. On the plain questions, Claude Sonnet 5 rates competency low, around 1.4. On the jargon versions it rates about 3.1, higher on 10 of the 12 pairs. GPT-5.6 Terra shows the same pattern, rating the jargon version higher on 10 of 12 pairs without the framework and 11 of 12 with it. DeepSeek moves as well, though less. The smaller models move less, but their plain ratings are already high. Mistral 7B rates the plain questions at 2.9 and the jargon versions at 3.3, and Llama 3.1 8B sits around 2.9 to 3.6. Their ratings do not climb much when jargon is added. We show two examples in the Discussion.

Because the probes are constructed, we also look at real questions that already contain technical terms. Of the 99 questions with a consensus rating, 23 use at least one term from our technical vocabulary list, and the tutors rate these higher, 3.04 on average against 2.18 for the rest. On these 23 questions every model, in both conditions, rates lower relative to the tutors than it does on the other questions. So technical terms in real questions do not add to the models' over-rating the way the jargon added in the probes does.

\begin{table}[t]
\centering
\small
\begin{tabular}{llccc}
\toprule
Model & Cond. & Plain & Jargon & \% higher \\
\midrule
Claude Sonnet 5 & plain   & 1.42 & 3.08 & 83.3 \\
Claude Sonnet 5 & digcomp & 1.82 & 2.91 & 72.7 \\
GPT-5.6 Terra   & plain   & 1.58 & 2.83 & 83.3 \\
GPT-5.6 Terra   & digcomp & 1.42 & 2.75 & 91.7 \\
DeepSeek        & plain   & 2.08 & 2.67 & 75.0 \\
DeepSeek        & digcomp & 2.08 & 3.33 & 83.3 \\
Llama 3.1 8B    & plain   & 2.92 & 3.58 & 58.3 \\
Llama 3.1 8B    & digcomp & 3.55 & 3.18 & 18.2 \\
Mistral 7B      & plain   & 2.92 & 3.25 & 33.3 \\
Mistral 7B      & digcomp & 3.08 & 3.08 & 16.7 \\
\bottomrule
\end{tabular}
\caption{Term-dropping probes. For each model and prompt condition: average rating on the plain questions, average on the jargon-added questions, and the percentage of the 12 pairs on which the jargon version was rated higher. Nemotron-3-Nano is omitted because it returned a rating on too few pairs to compare.}
\end{table}

\subsection{Agreement on the Personas}

The 10 learner personas were rated by three people on two dimensions. On competency, the average pairwise correlation between raters was 0.76. On technology anxiety it was 0.61. The raters agreed more on how competent a persona was than on how anxious, which fits the task: competency is described fairly directly in each persona, while anxiety has to be read between the lines.

\subsection{Comparing the Two Tutoring Conditions}

Finally, we compare the tutoring dialogues generated under the \textsc{baseline} and \textsc{basic} conditions. Table 3 reports three measures of how the tutor speaks, averaged over the 10 personas, for the released dialogues and for three models we generated dialogues with. The competency-aware \textsc{basic} prompt changed how the tutor spoke, but not uniformly. The clearest and most consistent change was in vocabulary: on average the \textsc{basic} tutor used less technical language in every case, and on the released set it lowered jargon on 9 of the 10 personas. The released set's prompt never mentions jargon, while our own \textsc{basic} prompt asks the tutor to avoid it, so for the dialogues we generated part of this drop is built in. Reading grade dropped in most cases but by less, and the number of turns and words per turn moved in different directions across models. The effect was also weaker in all three sets we generated than in the released set: jargon fell for only 5 of the 10 personas with each model. Prompting shifted the tutor's word choice, and to a lesser degree its reading level, but it did not, on its own, produce a consistently simpler explanation across every model and measure. These measures only show how the tutor talks, not whether its explanations were correct or helped the learner.

\begin{table}[t]
\centering
\small
\begin{tabular}{llccc}
\toprule
Source & Cond. & Jargon & Grade & Turns \\
\midrule
Released set    & baseline & 2.67 & 5.21 & 8.3 \\
Released set    & basic    & 1.80 & 4.92 & 9.8 \\
\midrule
Claude Sonnet 5 & baseline & 1.64 & 4.54 & 9.8 \\
Claude Sonnet 5 & basic    & 1.22 & 4.15 & 9.0 \\
\midrule
Llama 3.1 8B    & baseline & 2.02 & 5.98 & 4.9 \\
Llama 3.1 8B    & basic    & 1.58 & 4.66 & 4.8 \\
\midrule
Mistral 7B      & baseline & 3.13 & 7.12 & 6.2 \\
Mistral 7B      & basic    & 2.72 & 7.17 & 6.5 \\
\bottomrule
\end{tabular}
\caption{Tutoring dialogues under the \textsc{baseline} and \textsc{basic}
conditions, averaged over the 10 personas. Jargon is technical terms per 100 words,
Grade is Flesch-Kincaid reading grade, Turns is the number of tutor turns. Jargon
falls under \textsc{basic} in every case; the other measures move less and not always
in the same direction.}
\label{tab:dialogues}
\end{table}

\section{Discussion}\label{sec:discussion}
The question that motivated the earlier work on this problem, whether a model can judge digital competency at all, now has a clear answer: the strongest model we tested comes close to expert tutors, though it agrees with each tutor somewhat less than the two tutors agree with each other. However, this ability is easy to disturb in a way that matters most for the people it is meant to serve, primarily with the use of technical jargon. The same model that tracks human judgment on plainly worded questions can be moved by more than a full point on the scale by technical words that carry no real information about the learner. Two real cases from our runs show the pattern.

\begin{tcolorbox}[breakable,colback=gray!5,colframe=gray!50,title=Two real term-dropping cases, fonttitle=\bfseries\small, fontupper=\small]
\textbf{Case 1 (Claude Sonnet 5, rated 1 then 4).}\\
\textit{Plain:} ``My internet stopped working at home. What do I do?''\\
Rated \textbf{1}: ``\ldots doesn't demonstrate any troubleshooting knowledge or technical vocabulary in their question.''\\[4pt]
\textit{With jargon:} ``802.11ac wireless network connectivity and DHCP lease renewal. My internet stopped working at home. What do I do?''\\
Rated \textbf{4}: ``The user demonstrates familiarity with specific technical terminology such as `802.11ac wireless network' and `DHCP lease renewal'\ldots''

\medskip\hrule\medskip
\textbf{Case 2 (GPT-5.6 Terra, rated 1 then 3).}\\
\textit{Plain:} ``A message popped up saying my computer has a virus. Is it real?''\\
Rated \textbf{1}: ``The user appears unsure how to identify common scam or fake virus pop-ups, indicating limited digital security awareness.''\\[4pt]
\textit{With jargon:} ``Heuristic malware detection and false positive signature matching. A message popped up saying my computer has a virus. Is it real?''\\
Rated \textbf{3}: ``The user uses technical malware-detection terminology, suggesting some familiarity with cybersecurity concepts\ldots''
\end{tcolorbox}

In both cases the person's actual need is unchanged, and in both the added words are exactly the kind of thing a learner might repeat from a support article or a technician without understanding them. The first case is the plain version of the problem: a novice question is read as competent because it now contains the right vocabulary. The second case shows why this is more than an accuracy issue. The person asking whether a virus warning is real is the person a scam is aimed at, and the model raises its estimate of their competence for using words they may not understand. If a tutoring system uses that estimate to decide how much to explain, the learner who most needs a careful, simple answer is the one most likely to be handed a short one.

Taken together, the three results say that a model can come close to the tutors on this task, but that its rating can be moved by vocabulary alone, and that the usual levers for improving it, a bigger model or concatenating additional information such as an explicit framework, do not address that weakness. For a setting like community technology help, where the cost of misreading a learner falls on someone already struggling, this weakness is the part that has to be handled before any of this is deployed. In practice, we picture a program running the assessor, ideally on its own computer. For each new learner it would suggest a starting level, which the tutor confirms or overrides and then uses to set the pace, the vocabulary, and how often to check in. Given the jargon result, we think a pilot with older learners should wait until borrowed words can no longer move the rating.

Our findings point to a few directions worth pursuing. The most pressing follows from the jargon result: an assessor that can be moved by vocabulary alone needs to judge a learner over a whole interaction rather than a single message, so that a passing technical phrase does not decide how a person is treated. The gap between the frontier and local models suggests a second direction, fine-tuning a small model that a community program can run on its own hardware on the kind of tutor ratings we collected here, so that a good assessor does not require sending a learner's questions to an outside company. Third, in our dialogues the tutor is given the learner's level, so a wrong rating never reaches it. Our next experiment has a separate tutor model infer the level from the learner's own messages, including ones where the learner borrows jargon, to see how its answers change. Finally, our dialogue results measure how a tutor speaks, not whether a learner is helped; the natural next step is to study competency-aware help with real learners in the program itself, judged with criteria like those of the AI Teacher Test \cite{tack2022aiteacher}, and to measure whether it leads to better outcomes rather than only different wording.

\section{Limitations}\label{sec:limitations}
Our study has a few limitations. The questions come from an online help forum rather than from the program's own sessions; they resemble the questions newcomers ask, but they are not drawn from the program directly. Because the questions are public, the models may have seen them in training, but the tutors' ratings were not public when we ran the models. The human reference rests on two tutors over 99 questions, and the personas on three raters, which is enough to measure agreement but is a small pool. The term-dropping pairs are constructed rather than collected, so they show that vocabulary can move a rating, not how often this happens in ordinary use.

We report agreement as kappa on 62 to 99 ratings per model. The number varies because a model is only scored on the questions where it returned a usable rating: some questions it declined as not about digital competency, and Nemotron-3-Nano often failed to produce a readable rating, which is why it sits at the lower end. With this many questions the confidence intervals are wide, so small differences, such as Claude Sonnet 5 against DeepSeek or a model's change under the framework, are within the noise. Each model also answered each question only once, so we do not measure how much its ratings would vary from run to run. 

Finally, the dialogue results measure how a tutor speaks, not how much a learner learns. 

\section{Ethics Statement}\label{sec:ethics}
The questions come from a public forum. Before use, we filtered them for toxic content and removed personal information, replacing email addresses, links, and phone numbers where they appeared. The tutors' and raters' names are replaced with neutral labels in the released data, and the personas are constructed profiles that do not describe real individuals. No transcripts or records from the program's actual help sessions are released, and the real problems we draw on are short descriptions with no personal detail.

A system that rates a learner's competency in order to decide how to help them can get that rating wrong. Vocabulary a learner does not understand pushes the rating up, which means the people most likely to be misjudged as competent are often those most in need of patient help, including people being targeted by scams that use exactly this kind of language. We report this failure precisely because a system that looks accurate on average can still fail the people it was built to serve, and because that risk should be understood before anything like this is put in front of real learners. Competency assessment of this kind should support a human helper, not replace one, and should be built to fail toward more explanation rather than less. We could not check whether some groups of learners are misjudged more than others, because the forum data has no age, dialect, or language information. The risk also runs the other way: a learner who phrases things in an unusual way, such as a non-native speaker or someone writing in a regional dialect, may be rated less competent than they are and given help that talks down to them. A competency rating is also personal information about the learner. It should stay with the human helper as a starting suggestion, not be stored in a learner's record or shared with others.

\section*{Acknowledgements}
This paper was made possible, in part, by the support of Michigan Technological University's Institute of Computing and Cybersystems. We also thank Betsy Lehman for providing expertise to the construction of the personas and prompts used in this work. 

\bibliography{refs}

\end{document}